\newif\ifsubmission
\submissionfalse
\ifsubmission
  \documentclass[12pt]{article}
\else
  \documentclass[twocolumn,10pt]{article}
\fi
\ifsubmission
  \usepackage[a4paper,margin=2.5cm]{geometry}
\else
  \usepackage[a4paper,margin=1.9cm,columnsep=7mm]{geometry}
\fi
\usepackage{setspace}
\usepackage[T1]{fontenc}
\usepackage{newtxtext,newtxmath}
\usepackage{microtype}
\usepackage{graphicx}
\usepackage{array,booktabs,longtable}
\usepackage{xcolor}
\usepackage[font=footnotesize,labelfont=bf]{caption}
\DeclareCaptionLabelSeparator{natbar}{\,\textbf{|}\ }
\usepackage[colorlinks=true,linkcolor=blue!60!black,citecolor=blue!60!black,urlcolor=blue!60!black]{hyperref}
\usepackage[sort&compress]{natbib}
\bibpunct{}{}{,}{s}{}{\textsuperscript{,}}
\usepackage{multibib}
\newcites{methods}{Methods references}

\newcommand{\titleblock}[1]{\ifsubmission{\singlespacing#1}\else\twocolumn[{#1}]\fi}
\newcommand{\colfigwidth}{\ifsubmission0.7\textwidth\else\columnwidth\fi}

\ifdefined\LaTeXML\newcommand{\kgfig}{\includegraphics[width=1.65\textwidth]{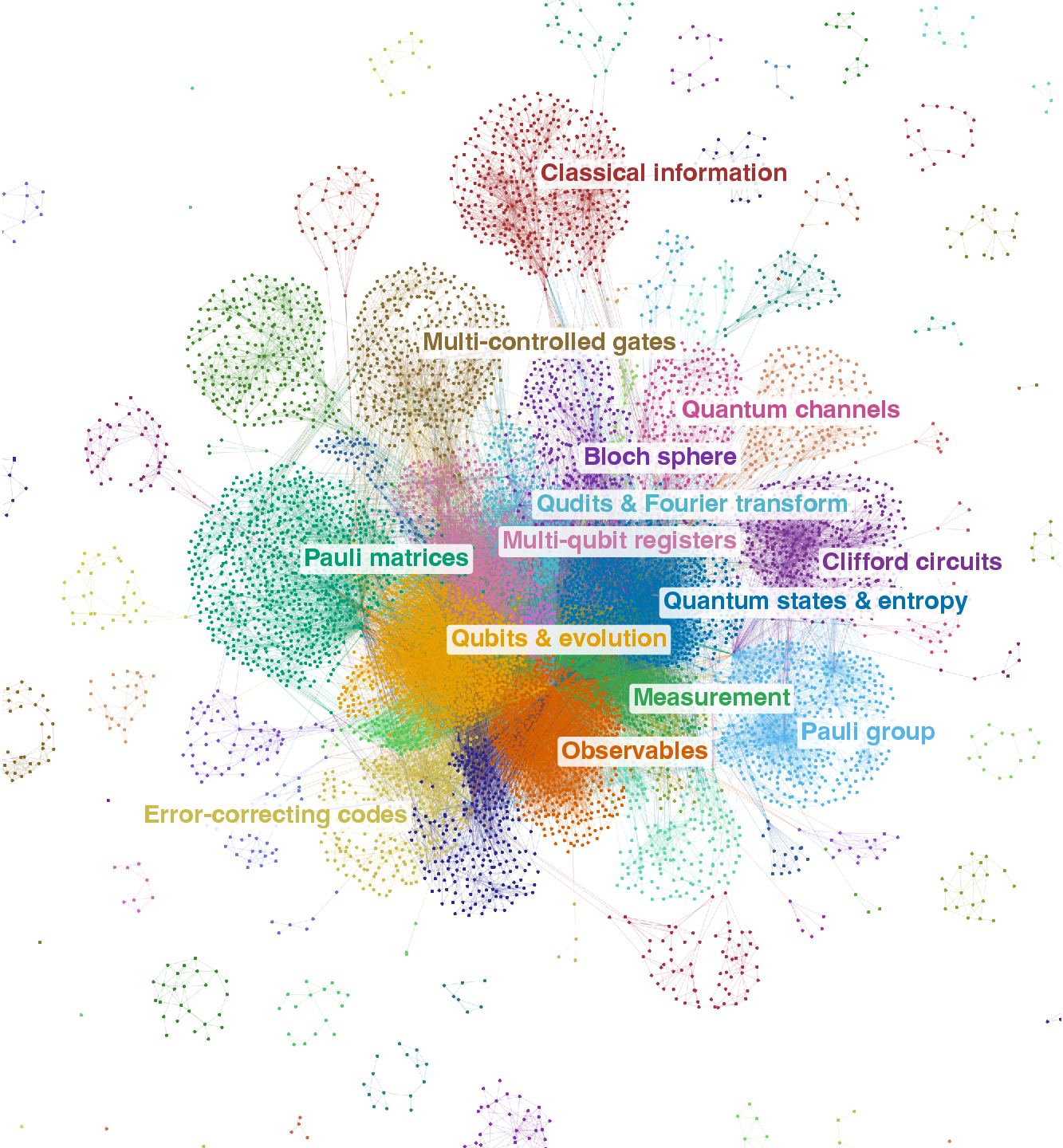}}\else\newcommand{\kgfig}{\includegraphics[width=\colfigwidth]{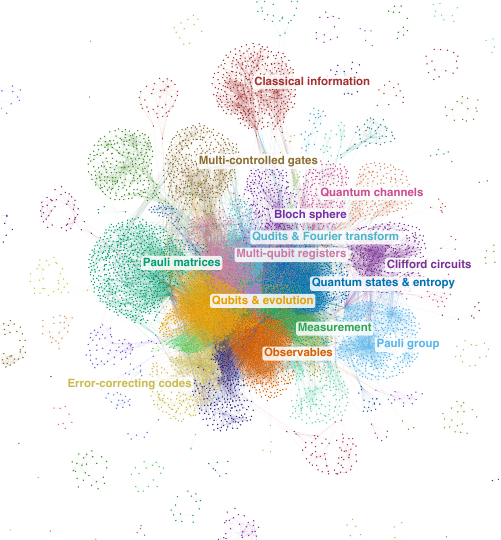}}\fi
\begin{document}
\ifsubmission\doublespacing\fi
\titleblock{%
\begin{flushleft}
{\Huge\bfseries Autonomous formalisation of finite-dimensional quantum mechanics grounded in axiomatic foundations\par}
\vspace{9pt}
{\large Weichen~Winston~Yin$^{1,*}$, Jacob~M.~Taylor$^1$, Dirk~R.~Englund$^{1,3,*}$, Frank~H.\,L.~Koppens$^{2,4,*}$\par}
\vspace{2pt}
{\small\itshape $^1$Axiomatic AI. $^2$Institut de Ci\`encies Fot\`oniques (ICFO). $^3$Massachusetts Institute of Technology (MIT). $^4$Instituci\'o Catalana de Recerca i Estudis Avan\c{c}ats (ICREA). $^{*}$Corresponding author(s): winston.yin@axiomatic-ai.com, dirk@axiomatic-ai.com, frank.koppens@icfo.eu\par}
\vspace{2pt}
\end{flushleft}
\vspace{12pt}
\ifsubmission\doublespacing\fi
{\bfseries\boldmath Formalisation in a proof assistant gives mathematics machine-checked rigour, and artificial intelligence (AI) now performs this \emph{autoformalisation} at scale. Physics has seen far less of this progress, although it arguably has more to gain. A formal physics library would trace every result back to its foundations, expose the assumptions and approximations that informal derivations leave implicit, catch errors reliably, and give AI-generated physics a verifier that checks not only its mathematics but its consistency with physical principles.
Autoformalising a physics library requires more than certifying the mathematical correctness of individual results, as in the recent autoformalisation of new proofs of mathematical conjectures. It must also ensure that the mathematics captures the physical meaning of the source text, distinguish between a physical concept and its mathematical representation, and be able to support a range of practical use cases. We present an agentic AI system that, given only the source text, a mathematical foundation and the postulates of quantum mechanics, autonomously plans, writes, reviews and repairs a Lean 4 library of finite-dimensional quantum mechanics, coordinating its agents through live knowledge graphs.
As a proof of concept, we applied the system to the textbook of Nielsen \& Chuang, a demanding test because it covers an entire field. Without human intervention in the content of any item, it formalised 505 of the 509 items within its scope and corrected 24 errors in the book. The same library then served as the foundation for formalising research results beyond the book, including three research papers and 28 landmark theorems.
To our knowledge, this is the first fully autonomous, textbook-scale autoformalisation of a field of physics, and the first physics library with a formally enforced postulate layer separating physics from mathematics. The system could be applied to any field of physics with a core of formal postulates.\par}
\vspace{16pt}
}

In a proof assistant such as Lean 4, every definition, theorem and proof is written as code that elaborates to an explicit term in dependent type theory, the formal logic on which Lean is built. The rules of dependent type theory are mechanical, so a computer can check that definitions and statements are well formed and that proofs are sound. \emph{Formalising} mathematics that would otherwise exist only in natural language or diagrams therefore sets a standard of rigour where no assumption is left implicit and no step is left as an exercise to the reader. This process is, however, tedious and demands highly specialised knowledge beyond the subject matter being formalised. \emph{Autoformalisation} with artificial intelligence (AI), in particular generative large language models (LLMs)~\cite{yang2024formal}, has dramatically lowered the barrier to translating informal mathematical arguments into a machine-checkable form and has scaled up the formal libraries produced~\cite{yang2023leandojo,azerbayev2023proofnet,azerbayev2023llemma,xin2024deepseekprover}. AI systems have achieved top performance in the International Mathematical Olympiad~\cite{hubert2025alphaproof} and can rapidly formalise mathematical proofs that would have taken a team of human experts years to complete~\cite{mathinc2025gauss,hariharan2026spherepacking}. Provided with source texts, AI systems have generated formal libraries of more than one hundred thousand lines of code~\cite{wang2026m2f} and tens of thousands of declarations~\cite{rammal2026formalizing}. 

In contrast, physicists have only recently begun building formal libraries in a proof assistant, often with the help of AI, following a decade of formalising quantum protocols and quantum computation in earlier proof assistants~\cite{boender2015quantum,bordg2020certified}. Recent work includes a community-maintained physics library~\cite{toobysmith2024heplean}, quantum field theory axioms~\cite{douglas2026qft}, formalisations of individual results in quantum information such as Shor's factorisation algorithm~\cite{peng2022shor}, the generalised Stein's lemma~\cite{meiburg2025stein}, quantum error correction algorithms~\cite{ehatamm2026qec} and an AI-discovered resolution of an open quantum-optimisation conjecture~\cite{kol2026quantum}, agentic theorem-proving frameworks aimed at quantum physics~\cite{breen2025axprover}, and formalisations in chemical physics~\cite{bobbin2022chemical} and quantum computing for power-systems analysis~\cite{khanpour2026powerflow}. These efforts hand the checking of the formal parts of physical reasoning to a machine, at a level of rigour rarely reached in physics. None has yet reached the scale of a whole textbook, and formalising every item of a textbook makes the challenges described below far more pronounced than they are for a single result.

\paragraph{Challenges in physics formalisation}\mbox{}\\
Formalising physics shares some challenges with formalising pure mathematics, but also raises challenges unique to physics. The first challenge is meaning: whether the formalised statement means, rigorously and physically, what its source intended. It can fail in three ways. (F1) A statement can pass the machine verifier and still fail to capture the semantics of the concept it represents~\cite{mohammad2026faithfulness,dai2026signal,klowden2026}. (F2) It can be formally correct yet logically weaker than its source, for example because it adds assumptions or proves only part of the claim~\cite{meadows2026formalscience,meek2026formalizing,lu2026tensor}. (F3) It can compile while carrying no trace of the physical interpretation assigned to its underlying mathematical objects, and so be indistinguishable in code from an object used for a different purpose.

The soundness of a proof can be checked mechanically, but none of these three failure modes has a complete, automatic solution. Existing systems that autoformalise mathematics textbooks still require some human input during the run, from occasional interaction over a week-long run~\cite{gloeckle2026textbook} to a few messages of general advice a day~\cite{rammal2026formalizing}. Their faithfulness is judged by AI reviewers and rubric scores or certified by human experts statement by statement~\cite{yanahama2026leanatlas,mohammad2026faithfulness,wang2026m2f,hubert2025alphaproof}. F3 has no counterpart in mathematics, and neither kind of review checks it deterministically.

A second challenge arises purely from scale: (S1) Formalising an entire textbook requires many AI agents to build one shared library in parallel. Agents working on different parts of the book may not see each other's progress and may independently re-implement the same concept or lemma, fragmenting the library into formally unrelated pieces. (S2) Code written at this scale can be organised poorly, hurting readability and reuse, or fail to compile at all.

\begin{figure}[t]
\centering
\includegraphics[width=\colfigwidth]{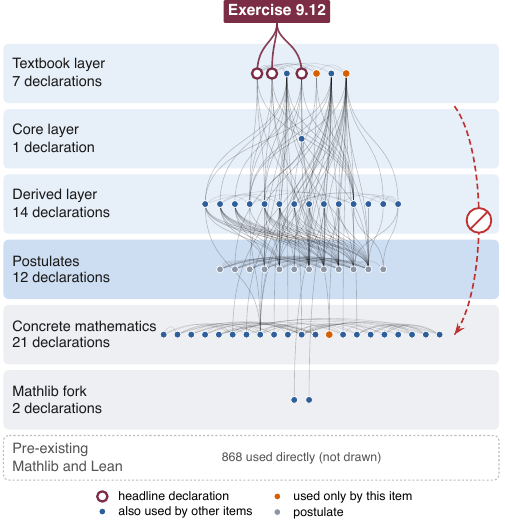}
\caption{\textbf{The library's layers, shown for one item.} Everything that Exercise 9.12 depends on, arranged in layers from the textbook (top) to Mathlib (bottom). Outlined dots are the exercise's three headline declarations. The other 54 dots are the definitions and theorems they rely on, directly or indirectly, and lines show the connections. A single exercise thus draws on every layer. The crossed arrow marks a shortcut the grounding linters reject: physics statements that bypass the postulates. The 868 pre-existing Mathlib and Lean declarations used directly are summarised, not drawn.}
\label{fig:layers}
\end{figure}

\paragraph{Library design}\mbox{}\\
Our system formalises the contents of a textbook, here that of Nielsen \& Chuang~\cite{nielsen2010quantum}, into a single Lean library (Fig.~\ref{fig:kg}). The library is designed to separate mathematics from physics, with the postulates of quantum mechanics as the dividing line. A Lean \emph{declaration} (a named definition or theorem) counts as physics if its statement depends on the postulates, directly or indirectly; otherwise, it counts as mathematics. The library's six layers (Fig.~\ref{fig:layers}) refine this division, with two layers of mathematics beneath the postulates and three of physics above.

Each \emph{item} of the textbook (a numbered exercise, problem or theorem) is formalised as one or more declarations, which do not have to be confined to one layer: each is placed according to its own statement.

To prevent an agent from formalising quantum mechanical statements without reference to the postulates, we deterministically check that statements in the core and textbook layers do not refer directly to the underlying matrices and vectors, so any quantum mechanical content they contain must come through the postulates (we call such statements \emph{grounded}). This is implemented as Lean linters we call the \emph{grounding linters}.

The postulates themselves are kept small. We use six standard postulates from the foundations of quantum mechanics, which together cover the four postulates of Nielsen \& Chuang in the density-operator form of its Section~2.4:
\begin{enumerate}
\item \emph{States.} Each quantum system has a finite-dimensional complex Hilbert space, and its state is a density operator on that space, a positive operator of trace one. Pure states are unit vectors.
\item \emph{Observables.} A measurable quantity is a self-adjoint operator on the system's Hilbert space. Its eigenvalues are the possible measured values, and its expectation value in the state $\rho$ is $\mathrm{tr}(A\rho)$.
\item \emph{Measurement and the Born rule.} A measurement is a finite family of measurement operators $M_i$ with $\sum_i M_i^\dagger M_i = 1$. Outcome $i$ occurs with probability $p(i) = \mathrm{tr}(M_i \rho M_i^\dagger)$.
\item \emph{Collapse.} After outcome $i$, the state of the system is $M_i \rho M_i^\dagger / p(i)$.
\item \emph{Evolution.} A closed system evolves by a unitary operator $U$, which takes the state $\rho$ to $U \rho U^\dagger$.
\item \emph{Composite systems.} The Hilbert space of a composite system is the tensor product of the Hilbert spaces of its parts.
\end{enumerate}
These are the standard axioms (postulates) of textbook quantum mechanics. They are not arbitrary: reconstructions derive them from operational principles~\cite{hardy2001axioms}, and small changes to them lead to failures, leaving either no nontrivial dynamics, as when probabilities are computed from a $p$-norm of the amplitudes with $p \neq 2$, or superluminal signalling~\cite{aaronson2004island}. Whether the measurement postulates must be assumed is contested: the form of the Born rule has been derived from symmetry~\cite{zurek2005envariance,hossenfelder2021born}, and both measurement postulates have been argued to follow from the others~\cite{masanes2019measurement}, although this is disputed~\cite{kent2025measurement}.

We adopt all six as postulates without claiming that any of them is independent of the others. Because each is implemented as a separate set of declarations, each physics result can be traced to the one or more postulates that it relies on. To audit the formalised postulates, a physicist needs to read only their definitions and theorem statements: about 280 lines of Lean, not counting proofs and documentation. Once implemented, the postulates are kept fixed throughout the autoformalisation.

\begin{figure}[t]
\centering
\kgfig
\caption{\textbf{The verified library as a network.} Each dot is one definition or theorem (9{,}742) from the textbook and each line joins a result to one it uses (64{,}955). Results that use one another heavily are drawn close together and share a colour. These groups were found from the links alone, without reference to the book's chapters (Methods). Recognisable topics in quantum information arise as clusters and are labelled.}
\label{fig:kg}
\end{figure}

\paragraph{Autonomous workflow}\mbox{}\\
Before the autonomous workflow starts, a physicist with Lean expertise formalises the six postulates, extending a fork of the community mathematics library Mathlib to support density operators.

\begin{figure*}[t]
\centering
\includegraphics[width=\ifsubmission0.95\textwidth\else0.5\textwidth\fi]{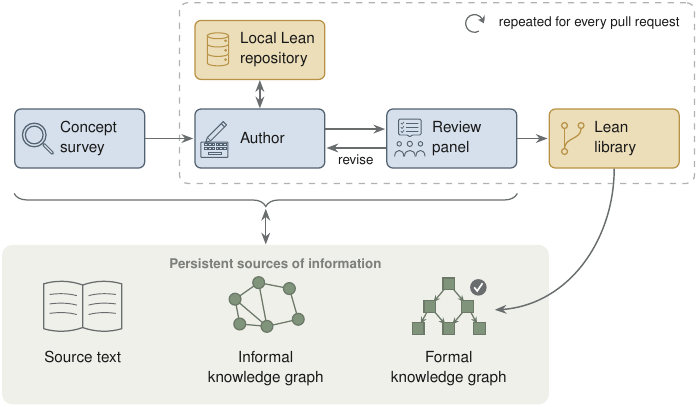}
\caption{\textbf{The autonomous formalisation workflow.} Before any code is written, a concept survey extracts an informal knowledge graph of the book's concepts from the source text. Each item is then formalised as a sequence of pull requests (proposed code changes), which its author agent plans and revises as it works. Every pull request passes three checks before it is merged into the library. Lean verifies that every proof is complete and uses only the standard axioms. The grounding linters verify that physics statements are built from the postulates. A panel of AI judges assesses faithfulness to the book, physical meaning, non-vacuity (not being trivially true) and code quality. Items are taken from a shared queue and formalised in parallel. Agents interact with the three persistent sources of information as their roles allow. Humans set only the postulates and the rules of review, before the run begins.}
\label{fig:concept}
\end{figure*}

The autonomous workflow then proceeds in three stages. (1) An AI agent extracts the items from the book and makes an initial classification of each as mathematics, physics or not formalisable. (2) An AI agent collects the book's concepts into an informal knowledge graph, linking those already formalised in Mathlib or the postulates to their Lean declarations. (3) Agents autoformalise each item and review the results, orchestrated by a deterministic program that works on multiple items in parallel (Fig.~\ref{fig:concept}). Items are taken from a shared queue roughly in the book's chapter order. We ran no more than 12 items concurrently, as an item could need infrastructure that another item is still building, or agents could contend for the same concepts and wait on each other (S1).

For each item, an author agent plans a dependency graph of pull requests (proposed additions to the library), each a self-contained piece of work such as a concept, a missing prerequisite or a refactor. It then writes the Lean code, submitting it for review. Three checks must pass. First, Lean confirms that every proof contains no unproved step (marked \texttt{sorry}) and uses only the standard axioms. Second, the grounding linters confirm that every declaration in the core and textbook layers is grounded (addressing F3). Third, a panel of up to three AI judges unanimously agrees that the pull request is faithful, physically meaningful, not vacuous and well written (F1, F2 and S2). Only then is the pull request merged into the library. Otherwise, it is sent back to the author for revision. The median item went through three rounds of review.

The design keeps human input and subject-specific instruction to a minimum. Humans set only the postulates and the rules of review, all before the run began, and did not intervene in the content or direction of any item. Beyond the postulates and a few examples of which layer a declaration belongs in, the agent instructions for the author and judges contain no quantum information content. During the textbook formalisation, the agents did not access the open internet for any content, so the domain knowledge, the solutions to exercises, the proof strategies and the errors found all came from the book or the model itself (Methods).

\paragraph{Knowledge graphs and tools}\mbox{}\\
The agents are given access to tools exposed by the Model Context Protocol (MCP). A Lean language server lets an author compile its code and inspect the live proof states as it writes. The informal knowledge graph records the book's concepts and each item's planned pull requests as dependency graphs with thousands of nodes. Each node carries metadata, such as the formalisation status of a concept or a pull request, that is updated as the formalisation progresses.

In the formal knowledge graph (Fig.~\ref{fig:kg}), an edge connects two declarations exactly when one uses the other in its statement or its proof, including implicit uses that are not visible in the source code. We generate the graph from the kernel-checked Lean terms. A vector index is built for the declarations to enable semantic retrieval within the current library. Earlier Lean dependency graph tools~\cite{asher2025leanexplore,cabral2025proofflow,wang2025aria,rammal2026formalizing,yanahama2026leanatlas} serve other purposes (Methods), and Lean blueprints~\cite{massot_leanblueprint} coordinate collaborative projects through dependencies declared by hand.

Before writing new code, an author agent can ask either graph whether a concept or lemma already exists, so duplicates are caught before they enter the library (S1). As both knowledge graphs can be queried by multiple agents concurrently, they serve as a shared source of information and a platform for project coordination.

\paragraph{Results}\mbox{}\\
Of the book's 687 items, 509 are in scope. We excluded items that cannot be formalised, such as essay questions and plots, as well as Chapter 1's overview, Chapter 3's classical computer science, the appendices and the parts of Chapter 7 that need an infinite-dimensional Hilbert space. The system formalised 505 of them, adding 7{,}708 theorems and 1{,}898 definitions to the library; the other four are claims about computational cost, which the library had no means to express (Methods). Every formalised item passed all three checks on merging.

After the run, AI agents audited all 505 formalised items against the book and the final library under six rules fixed by the authors (Methods). They judged 433 items (86\%) to capture the book's statement in full, 56 in part and 16 as borderline. Most of the remaining 72 items are claims about resources and procedures (operation, query and gate counts, explicit circuits, fault-tolerant constructions and protocols), whose primitives, such as a circuit model with a fixed gate set or a model of noise, were not part of the frozen postulate layer. The agents therefore defined these primitives themselves during formalisation, and the grounding linters had no reference against which to check them. These primitives, together with a cost model for classical computation, could instead be defined ahead of time, frozen and added to the grounding linters' checks, at the cost of a somewhat larger postulate layer for a human to audit.

The formal knowledge graph organises itself into the topics of quantum information. When declarations are grouped only by how tightly they depend on one another, ignoring the book's chapters and the library's layers, familiar subjects emerge, from quantum states and entropy to Clifford circuits and error-correcting codes (Fig.~\ref{fig:kg}). The most widely used declarations are the three Pauli matrices, each a dependency of 26--31\% of the formalised items, more than even the qubit (25\%).

\paragraph{Example: postulate grounding in practice} \mbox{}\\
Exercise 4.32 asks whether an unread measurement of one half of a bipartite system disturbs the reduced state of the other half: the no-signalling property that prevents a distant measurement's outcome, or even the choice of what to measure, from carrying information. Its formalised statement is
\begin{quote}\ttfamily\scriptsize
theorem unreadState\_reducedLeft\_onRight (m : Measurement $\iota$ T) ($\rho$ : State ($S \otimes T$)) :\\
\phantom{th}((m.onRight S).unreadState $\rho$).reducedLeft = $\rho$.reducedLeft
\end{quote}
Every constant named in the statement traces back to the postulates: \texttt{Measurement} and \texttt{State} are Postulates 3 and 1, the composite type $S \otimes T$ is Postulate 6, and the operations \texttt{onRight}, \texttt{unreadState} and \texttt{reducedLeft} are each a single definition away from these. The statement is therefore grounded.

Most items depend on more of the library than this. Exercise 9.12, for example, asks for the trace distance between two qubit states after a depolarising channel, using the Bloch representation, and a proof that the channel is strictly contractive. The three \emph{headline declarations} that state its result depend on 12 declarations in the postulates and 42 that the agents added, spanning every layer of the library (Fig.~\ref{fig:layers}): from the Pauli matrices in concrete mathematics, through trace distance in the derived layer, to strict contractivity in the core layer. All but three of those 42 are also used by other items.

\paragraph{Results requiring new theory} \mbox{}\\
The system also formalised several results that are harder to formalise than their textbook proofs suggest, building the intermediate results they require without any human prompting. Strong subadditivity of the von Neumann entropy (Theorem 11.14), proved by Lieb and Ruskai in 1973~\cite{lieb1973ssa} and one of the deepest results in quantum information theory, was formalised in full. Its textbook proof relies on Lieb's concavity theorem, an operator inequality that the agents formalised from scratch. Uhlmann's theorem (Theorem 9.4) gives the fidelity between two states as a maximum over their purifications. These purifications live in an auxiliary (ancilla) system of unbounded dimension; an informal proof can assert that one exists, but a formal proof has to construct it. The agents also formalised the Holevo--Schumacher--Westmoreland theorem (Theorem 12.8) on the classical capacity of a quantum channel.

\paragraph{Errors in the textbook} \mbox{}\\
The agents corrected 28 printed statements, 16 of them with a formal refutation (a proof of the statement's negation). Separate AI agents, following a rubric and working independently of the system, re-checked all 28 and found 24 errors and four ambiguities that a clarification in the book would resolve. Twenty of the 24 errors appear in the authors' errata~\cite{nielsen2004errata} or in published solution sets, and the remaining four are minor (Methods; Extended Data Table~\ref{tab:errata}).

\begin{figure*}[t]
\centering
\includegraphics[width=0.86\textwidth]{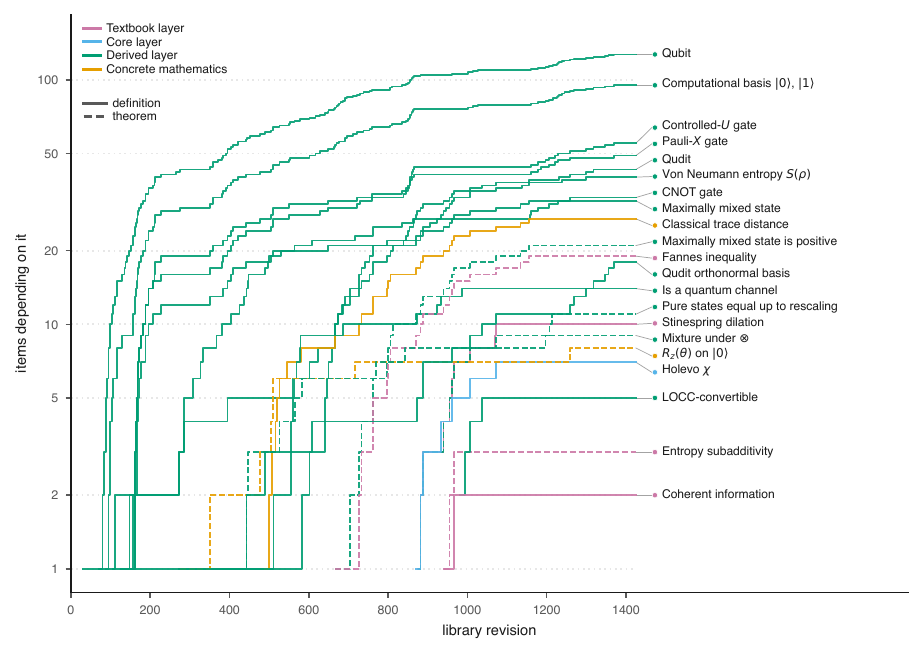}
\caption{\textbf{Reuse of verified results compounds over the project's history.} Each curve follows one of 21 definitions and theorems in the library and counts the items whose formalisation depends on it, directly or indirectly. A curve starts when the first item depending on it is added to the library and rises as more items are added in later revisions. The counts are computed from the formal knowledge graph at a subset of the library revisions (Methods).}
\label{fig:reuse}
\end{figure*}

\begin{figure*}[t]
\centering
\includegraphics[width=\textwidth]{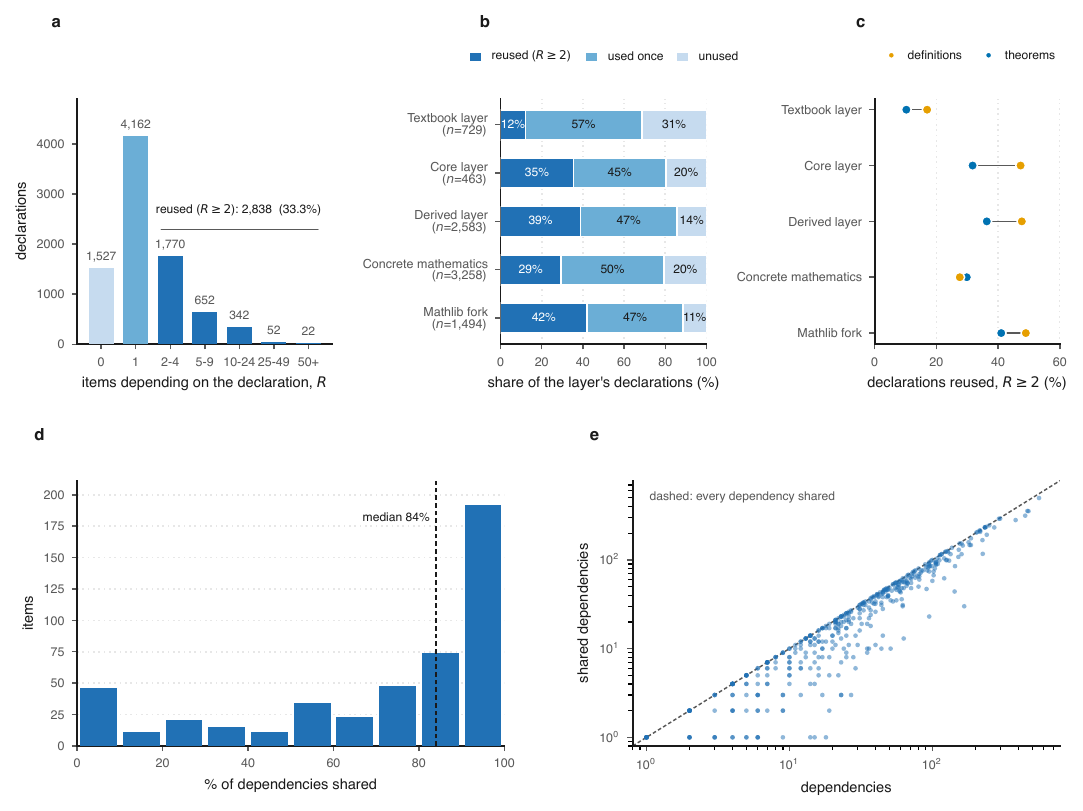}
\caption{\textbf{Sharing of declarations among formalised items, per declaration and per item.} \textbf{a--c,} Per declaration, over the 8{,}527 declarations the project added that are not themselves headline declarations (the theorems stating an item's result). \textbf{a,} Number of items that depend on each declaration, $R$. \textbf{b,} Each layer's composition: the share of its declarations used by two or more items, by exactly one and by none. \textbf{c,} The reused share ($R \geq 2$), split into definitions and theorems. Definitions are reused more than theorems in every layer except concrete mathematics. \textbf{d,e,} Per formalised item, over the 475 items that depend on anything else the project added (Methods). \textbf{d,} Items by the share of their dependencies, direct or indirect, also used by another item. Dashed line represents the median. \textbf{e,} Shared against total dependencies per item, showing that the sharing remains high for items with many dependencies. Throughout, only declarations the project itself wrote are counted. Pre-existing Mathlib is excluded.}
\label{fig:reusestats}
\end{figure*}

\paragraph{A library that builds on itself} \mbox{}\\
Physicists rarely derive every result from first principles. Instead, they take previously established results as their starting point and derive new results from them. Scientific results earn their standing gradually, through peer review and replication. An autoformalised library accumulates in a similar way, with a different source of standing. When a concept is first added to the formal library, there is no kernel-checked guarantee that the formalisation captures its intended meaning. However, as the library grows and more results that depend on the concept are proved, an incorrectly formalised concept becomes less and less likely to go unnoticed. This argument requires a library that builds on previous results, rather than splintering into isolated proofs that rederive shared foundations.

We therefore measured how often formalised items share foundational concepts as the library grew. This was enabled by the formal knowledge graph, which indexes the library's dependency structure at individual revisions. High sharing means that the system builds on theory already in the library rather than duplicating it. For a set of representative declarations, Fig.~\ref{fig:reuse} shows how many formalised items depend on each as a function of library revision. Many declarations keep gaining dependent items until the end of the run, including some introduced late. The Stinespring dilation of a channel, for example, entered the library more than halfway through the run and is used by nine later items.

For the median item, 84\% of its dependencies are shared with other items, and 28\% of items have no dependencies unique to them (Fig.~\ref{fig:reusestats}d). Of the 8{,}527 non-headline declarations the agents added, 33\% are used by two or more items (Fig.~\ref{fig:reusestats}a; Methods). These statistics show that each item's dependencies are dominated by a minority of widely used declarations such as the Pauli matrices. As a result, the system becomes more effective during the run even though the underlying model is unchanged. As the library grows, a larger fraction of each new item can be proved from declarations that already exist, as Figs.~\ref{fig:reuse} and \ref{fig:reusestats} show.

\paragraph{Formalising without earlier results} \mbox{}\\
Giving the system prior results in the library to build on measurably affects the ``completeness'' of the formalisation (F2). To see this, we ran the system separately on Exercise 12.31 alone (``bare runs''), starting from only the postulates and the Mathlib fork, with no other items in the library. Exercise 12.31 asks the reader to show that the entropy of a quantum state limits how much information an eavesdropper who fully controls the channel can extract. The book proves this in two steps, and the first is Holevo's bound (Theorem 12.1).

In the main run, the library already contained Holevo's bound when the system reached this exercise, and the system formalised the exercise correctly, with no additional assumptions or missing steps. In one bare run, with access to neither the formal nor the informal graph, the system assumed the Holevo bound as a hypothesis instead of proving it (F2). In another bare run, which had access to the informal graph for planning, the headline theorem proves only the second step. The eavesdropper's information does not appear in its statement, so it no longer needs Holevo's bound. The theorem is true, but on its own it does not show that the entropy limits what the eavesdropper can learn (F1). The judges failed to catch the F1 or F2 failures and accepted both versions. A more stringent rubric might let the judges catch these failures. Still, the main run formalised the statement completely and the bare runs did not, which shows the value of building a formal foundation before formalising more advanced results. The capabilities of the formalisation system therefore improve during the run, as more and more results are added to the library.

\paragraph{Beyond the textbook}
\mbox{}\\
The system can also formalise results beyond Nielsen \& Chuang. Building on the same library and with a similar workflow, it autonomously formalised results from three research papers and 28 landmark theorems. From the papers, it formalised Appendix~D of a study of Clifford circuits for CSS codes~\cite{albert2026transversality} (Code availability), the three-qubit GHZ and W entanglement classes of D\"ur, Vidal and Cirac~\cite{dur2000threequbits}, and the main result of Tabia, Chen and Hsieh~\cite{tabia2026twocopy} for every $d \geq 3$. The landmark theorems include the Kochen--Specker theorem in Cabello's 18-vector form, the Coffman--Kundu--Wootters monogamy inequality, the no-broadcasting and no-deleting theorems, the Peres positive-partial-transpose criterion and the quantum leftover hash lemma.

\paragraph{Use cases}\mbox{}\\
Formalising physics builds a digital index of physical reasoning. Each result in the library is stored with the definitions and earlier results that its statement and proof use, and the formal knowledge graph makes these links searchable (Fig.~\ref{fig:kg}). Instead of trusting a physics text, a physicist can query the formal library for a rigorous answer to the question ``which assumptions does this result depend on?'' without having to reconstruct a derivation by hand or trace the citation chain. Formalisation with this system also finds errors in its source, such as the 24 errors it found in Nielsen \& Chuang. Other recent formalisations have likewise found errors and gaps in the published physics literature~\cite{toobysmith2026higgs,zhao2026chsh,meiburg2025stein,jing2026qnn}.

The bundled structures of the postulate layer let us state physical concepts in a physicist's own vocabulary. For example, a qubit is the quantum system \texttt{qubit}, and a state of it is \texttt{($\rho$ : State qubit)}, rather than an operator that carries its defining conditions as separate hypotheses.\footnote{Without the postulate layer, a qubit state would be written \texttt{($\rho$ : EuclideanSpace $\mathbb{C}$ (Fin 2) $\to$L[$\mathbb{C}$] EuclideanSpace $\mathbb{C}$ (Fin 2)) (hpos : $\rho$.IsPositive) (htr : LinearMap.trace $\mathbb{C}$ \_ ($\rho$ : \_ $\to_{\ell}$[$\mathbb{C}$] \_) = 1)}.} The grounding linters ensure that statements in the core and textbook layers are phrased with these structures, so a physicist needs little Lean or Mathlib expertise to read what has been proved. The headline declarations also form AxQM~\cite{yin2026axqm}, a benchmark of 1{,}019 formal proof-synthesis tasks for AI systems and, to our knowledge, the largest of its kind in physics.

\paragraph{Outlook}\mbox{}\\
Our method also applies beyond quantum information. Any field with a source text and an axiomatic core small enough to freeze in advance (e.g. thermodynamics, mechanics, optics, or control theory and verified numerical or cyber-physical methods~\cite{doll2026control,tekriwal2021lax,huerta2024scalable}) could be formalised the same way. The approach is trustworthy because the postulate layer is small: a human needs to check that a closed set of postulates is formalised correctly, and that further physical concepts are built correctly from them, without examining the mathematical representation of each derived concept.

With this system, the library can grow autonomously and potentially indefinitely. The two knowledge graphs could also be used to search for existing results and plan new ones. Run at scale, our system could identify and prove theorems that follow from established physics but have not yet been formally stated. A larger, physically grounded library widens the set of open problems that can be posed this way, and we therefore plan to scale up the autoformalisation of quantum mechanics and extend it to other fields.

\begingroup\footnotesize
\bibliographystyle{naturemag}
\bibliography{refs/references}
\endgroup

\section*{Methods}
\begingroup\small
\renewcommand{\tablename}{Extended Data Table}

\paragraph{Scope and completeness.}
Of the book's 687 items, 34 cannot be formalised because they are essay questions, plots, numerical estimates and the like. We excluded 144 more by design: Chapter 1's overview (one item), Chapter 3's classical computer science (38), the appendices (90) and 15 items of Chapter 7, most of which are general mathematics or need an infinite-dimensional Hilbert space. That leaves 509 items in scope, of which 505 were formalised. The other four (Problems 4.2, 6.1 and 6.3, and the threshold theorem for fault-tolerant computation) are claims about computational cost, which the author agents set aside because the library had no model of cost at the time. A strict audit, comparing each of the 505 formalised items in the final library with its statement in the book, finds that 433 capture it in full, 56 in part and 16 borderline. The missing parts are mostly ones the library has no apparatus for, such as the $O(L^3)$ operation counts of Theorems 5.1 and 5.2, a circuit for the quantum Fourier transform modulo a prime (Problem 5.1) and the fault-tolerant constructions of Section 10.6.

\paragraph{Audit of the formalised items.}
After the run, AI agents with read-only access audited each formalised item against its printed statement in the book and its headline declarations in the final library, reading the theorem statements themselves. An item is complete if every claim it makes is proved as a formal theorem; partial if a claim is missing, weakened or stated only in documentation; and borderline otherwise.

The audit applied six rules, fixed by the authors in advance, to cases that recur in the book. When an exercise claims that a task takes a certain number of operations, gates or queries, that claim has to be proved. When the book asks for a circuit, measurement, protocol or code, the formalisation has to write one down and prove that it works; proving that one exists is not enough. Questions such as ``explain how'' or ``why'' count as claims whenever their answer can be stated as a theorem. A gate count is accepted only if it is read off an explicit circuit in the book's gate set that is proved to implement the intended unitary. Where the book's statement is wrong, the item is complete once the corrected statement is proved (see Errors and ambiguities in the textbook). An item is judged on its result alone, so a proof that takes a different route from the one the book suggests still counts as complete. Of the 505 items, 433 are complete, 56 partial and 16 borderline.

\paragraph{Library architecture and postulate grounding.}
The library is organised into the six layers of Fig.~\ref{fig:layers}. The postulate layer consists of bundled primitive types (quantum system, state and pure state, observable, measurement, unitary evolution and composite systems), each carrying its mathematical object together with its defining conditions. Their definitions and theorem statements come to about 280 lines; the rest is proofs and file structure. These 280 lines are what an auditor must read to check that the layer means what it should. This layer is unchanged throughout the autoformalisation and serves as the machine-checked dividing line between mathematics and physics content in the library. These 106 declarations and 9 notations are the files directly under \texttt{AxQM/Postulates} in the public repository (see Code availability); its subfolder \texttt{API} is the API layer.

Two layers of mathematics lie below the postulate layer. The Mathlib fork holds the general mathematical theory on which the library is built. It branches from \texttt{leanprover-community/mathlib4} at commit \texttt{e560e3ad} (6 April 2026), on Lean toolchain \texttt{v4.30.0-rc1}. Before autoformalisation began, the fork's additions to Mathlib included the operator theory on which the postulates are built, such as density operators, positive operator-valued measures, partial traces and purifications. During autoformalisation, the agents added, for example, Shannon entropy and Fano's inequality, the capacity of discrete memoryless channels, the Hamming codes, majorisation and the Lie--Trotter product formula. The concrete mathematics layer contains mathematical content that likely does not meet Mathlib's standards for generality, such as specific matrices and vectors. Neither mathematics layer may depend on the postulates.

Three physics layers build on the postulate layer. The derived layer holds physical quantities and operations defined from the postulates, such as entropy and fidelity, together with their expressions in terms of the underlying matrices. The core layer holds theory stated using the postulates and the derived quantities without direct reference to those matrices. The textbook layer is the entry point to each item's formalisation: it either contains the item's headline declarations, stated and proved with the shared theory, or points through documentation to headline declarations in other layers.

Deterministic grounding linters, run on every change to the library, enforce which declarations each layer may depend on, directly or indirectly. 

\paragraph{The knowledge graphs.}
The informal knowledge graph of the concept survey (main text, Stage 2) is a persistent graph database with a custom schema, built by an AI agent reading and writing it through custom MCP tools. The author agents later maintain their pull request plans in the same database. When multiple agents are working in parallel, they are able to read from and write to the same shared informal knowledge graph, with mechanisms to avoid collision and duplication of work.

The formal knowledge graph is a versioned map of the growing library, extracted from the information available to the Lean kernel rather than from the source code. Each node represents a definition or theorem in the Lean library, and each edge represents a direct usage of a declaration in another declaration's statement or proof. Through custom MCP tools, an AI agent can search for declarations in the library using natural language and query the dependency structure at any point in the library's history. Fig.~\ref{fig:kg} includes the declarations Lean generates automatically from the postulates' structures. We found the figure's communities with the Louvain method as implemented in NetworkX, with edge directions ignored (resolution 1.3, which yields somewhat smaller communities than the default of 1; random seed 7); the layout is force-directed, with the members of each community attracted to one another.

Earlier Lean dependency graph tools serve other purposes: static search~\cite{asher2025leanexplore}, a scaffold for decomposing a single statement that is discarded afterwards~\cite{cabral2025proofflow}, transient memory for an agent working against an external library~\cite{wang2025aria}, cheat detection while authors search a separate index~\cite{rammal2026formalizing}, and a post-hoc index that reduces a reviewer's remaining workload~\cite{yanahama2026leanatlas}. Our formal knowledge graph indexes the system's own output and is updated as the library grows.

The formal graph informs AI agents' judgement but plays no role in certifying correctness: all certificates are computed from the compiled Lean library alone.

\paragraph{Reuse measurement.}
For each declaration the project added, we count the formalised items whose headline declarations depend on it, directly or transitively, through the formal knowledge graph at the final revision of the library; a headline declaration is not counted as used by its own item. For Fig.~\ref{fig:reuse}, the count is computed from the formal knowledge graph at each of the 791 revisions of the library. The per-item statistics of Fig.~\ref{fig:reusestats}d,e cover the 475 formalised items whose headline declarations depend on anything else the project added; the remaining 30 items are either already in Mathlib or proved directly from it. A declaration is \emph{shared} if two or more items depend on it. Counted per declaration, 33\% of the 8{,}527 non-headline declarations the project wrote are shared (Fig.~\ref{fig:reusestats}a). This low per-declaration share is consistent with the higher per-item figures of the main text, for the following reason. A shared declaration counts towards the dependencies of every item that uses it, while a declaration used by one item or by none counts at most once, so a minority of widely used declarations makes up most of each item's dependencies. A related measure has been reported for a human-directed AI formalisation of the Vlasov equation, in which 49 of 299 declarations (about a sixth) separate into a self-contained layer of general mathematics that compiles against Mathlib alone~\citemethods{miller2026vlasov}.

\paragraph{Web access.}
During the textbook run the agents had no web search or web fetch tools, and a scan of the run logs found no other access to the open internet apart from the project's own GitHub repository; the formalisations beyond the textbook (Results) were not restricted in this way.

\paragraph{Vacuity review.}
The judges reject a statement as \emph{vacuous} if it holds for a trivial reason that bypasses its intended content, for example, because no object satisfies its hypotheses, or because it holds only through a value that Lean assigns by convention, such as $x/0 = 0$.

\paragraph{Run statistics.}
The run ended on 19 August 2026, with every agent running on Claude Opus 4.8. It cost about \$46{,}000 in model usage over 1{,}525 agent-hours, a median of \$45 per item. Library statistics in the main text are measured at the end of the run.

\paragraph{Errors and ambiguities in the textbook.}
When an author agent concludes that a statement in its source is false, it proves the negation in Lean, usually with an explicit counterexample, and proves a corrected statement in its place. The system's own records of which items were affected proved unreliable, so we identified them from the final library: it refutes 16 printed statements of the book~\cite{nielsen2010quantum} and proves a corrected form of 12 more without stating that the printed form is false.

A Lean refutation or correction may itself misstate the printed claim, so each was re-checked by AI agents using a rubric, independently of the system and without reference to its notes. For each, the agent read the printed statement under the book's own conventions, checked the verdict by a computation independent of the Lean proof, checked that the Lean statements faithfully encode the printed claim and its correction, and searched the authors' errata~\cite{nielsen2004errata}, published solution sets and the literature for earlier reports (the system itself had no access to the open internet during the textbook run). Typographical slips that change no mathematical claim are not counted.

Extended Data Table~\ref{tab:errata} gives the outcome for each item. Of the 28 corrected statements, 24 are errors and four are ambiguities that a clarification in the book would resolve. Twenty of the 24 errors had been documented before~\citemethods{shor2006hw9,zakaryan2022solutions,weil2026solutions}, and the remaining four are minor. Ten of the 16 refutations prove exactly that the printed statement is false. Four target a real error but prove something slightly different from the printed statement's negation. The other two refutations show that the literal reading of two ambiguous statements is false.

\paragraph{Public release.}
The public repository contains the Lean library for Nielsen \& Chuang in a form adapted for release. It differs from the library at the end of the autoformalisation run in the four ways described below.

\paragraph{Mathlib.} During the run, the system worked in our own fork of Mathlib and modified its files (see Library architecture and postulate grounding). The release instead depends directly on Mathlib (commit \texttt{8b36beaa}, 18 November 2026, Lean toolchain \texttt{v4.36.0}), which now includes the same change to multilinear maps that our fork made. Our fork's additions to Mathlib are released in a separate directory, \texttt{ToMathlib}. The release uses the original Mathlib form of five lemmas that our fork had restated under different assumptions; the original form suffices for the Nielsen \& Chuang formalisation. Three declarations that the system added to Mathlib during the run have since been merged into Mathlib, and the release takes them from there.

\paragraph{Proofs and names.} Proofs were updated for the newer versions of Lean and Mathlib. All declarations keep their names except eight. The four declarations \texttt{hadamardABC\_\allowbreak A}, \texttt{hadamardABC\_\allowbreak B}, \texttt{hadamardABC\_\allowbreak C} and \texttt{hadamardABC\_\allowbreak A\_\allowbreak mul\_\allowbreak B\_\allowbreak mul\_\allowbreak C\_\allowbreak eq\_\allowbreak one} are renamed \texttt{hadamardWitnessA}, \texttt{hadamardWitnessB}, \texttt{hadamardWitnessC} and \texttt{hadamardWitnessA\_\allowbreak mul\_\allowbreak B\_\allowbreak mul\_\allowbreak C\_\allowbreak eq\_\allowbreak one}. The three lemmas whose names end in \texttt{\_\allowbreak mem\_\allowbreak stdSimplex} now end in \texttt{\_\allowbreak mem\_\allowbreak probSimplex}, because Mathlib has replaced the set \texttt{stdSimplex} by a structure. \texttt{ContinuousLinearMap.\allowbreak adjoint\_\allowbreak toLinearMap} is renamed \texttt{ContinuousLinearMap.\allowbreak adjoint\_\allowbreak toLinearMap\_\allowbreak of\_\allowbreak completeSpace}, because Mathlib now uses the old name for the converse equation. A few declarations were added during the update, among them \texttt{Real.probSimplex}, the set of probability vectors, which replaces \texttt{stdSimplex}.

\paragraph{Comments.} Long quotations from the book were replaced by one-sentence paraphrases that keep the item number and page, and comments that recorded the development process were removed.

\paragraph{Statistics.} The statistics in the main text were measured on the library at the end of the run. Measured the same way on the release, the formal knowledge graph has 9{,}739 nodes and 64{,}844 edges, three nodes and 111 edges (0.2\%) fewer than in Fig.~\ref{fig:kg}, because three declarations moved into Mathlib and some proofs were updated. All 1{,}109 headline declarations of the 505 formalised items are present. Their statements are unchanged except for four, whose instance hypotheses were adjusted to match Mathlib. We formally verified that each of the four is logically equivalent to its statement from the main run.

\paragraph{Use of AI.}
This work documents how AI was used throughout the formalisation. In addition, we used Axiomatic AI's Lemma, and Anthropic's Opus 5.5, to provide feedback, criticism, and improvements to the manuscript text.

\paragraph{Data availability.}
All data in this paper were derived from the Lean library described under Code availability. Readers who do not use Lean can explore the library at \url{https://octoinform.axiomatic.ai/}. For each formalised item, it explains in plain mathematical and physical language what the Lean statement says, and lets the reader follow the concepts and results it builds on, so that anyone can judge whether the formal statement says what the textbook intended.

\paragraph{Code availability.}
The Lean library formalising Nielsen \& Chuang, with its postulates, all six layers and every formalised item, is publicly available at \url{https://github.com/Axiomatic-AI/AxQMLib}. The formalisation of Appendix~D of ref.~\cite{albert2026transversality} is publicly available at \url{https://github.com/Axiomatic-AI/CliffordCSS}; the other formalisations beyond the textbook are available from the corresponding authors on request. The release differs from the library at the end of the run in ways that do not change what was formalised (Methods). The statistics in this paper were measured on the library at the end of the run. The grounding linters are not part of the release; the frozen postulates are the files directly under \texttt{AxQM/Postulates}.

\begingroup\footnotesize
\bibliographystylemethods{naturemag}
\bibliographymethods{refs/references}
\endgroup
\paragraph{Acknowledgements.}
We thank Luigi Massacci, Michail Karatarakis and Victor Galitski for their critical inspection of the code and for checking the faithfulness of formal statements to the textbook. 

\paragraph{Funding.}
The authors received no specific funding for this work.

\paragraph{Author contributions.}
W.W.Y.\ produced the foundational library of quantum physics, contributed to the development and testing of the agentic autoformalisation pipeline, performed the quality check and preparations for the library's release, and produced the figures. J.M.T.\ reviewed the code and checked formal statements against the textbook for faithfulness. D.R.E.\ proposed and carried out initial work on agentic formalisation grounded in the axioms of quantum mechanics, and its specialisation to quantum information and to Nielsen and Chuang in particular, including the restriction of the library to finite-dimensional Hilbert spaces. F.H.L.K.\ built the first agentic harness for autonomous formalisation of the Nielsen and Chuang textbook, produced the prototype of the foundational library of quantum physics grounded in the axioms of quantum mechanics, and, with W.W.Y., developed the harness that built the library at scale. All authors discussed the results and contributed to the manuscript. \

\paragraph{Competing interests.}
W.W.Y., D.R.E.\ and J.M.T.\ are affiliated with Axiomatic AI, and F.H.L.K.\ and D.R.E.\ are co-founders of Axiomatic AI.

\paragraph{Additional information.}
Correspondence and requests for materials should be addressed to Weichen Winston Yin or Frank H.\,L. Koppens.

\clearpage\onecolumn
{\Large\bfseries Extended Data\par}\vspace{2ex}
\begingroup\singlespacing\footnotesize
\setlength{\tabcolsep}{3pt}
\setlength{\LTcapwidth}{\textwidth}
\begin{longtable}{@{}>{\raggedright\arraybackslash}p{1.5cm}
  >{\raggedright\arraybackslash}p{6.4cm}
  >{\raggedright\arraybackslash}p{1.8cm}
  >{\raggedright\arraybackslash}p{2.3cm}
  >{\raggedright\arraybackslash}p{3.0cm}@{}}
\caption{\textbf{Statements of Nielsen \& Chuang that the system refuted or corrected, each re-checked independently.} Page and equation numbers refer to the tenth-anniversary edition~\cite{nielsen2010quantum}. \emph{Verdict}: \emph{Error} if the printed statement is false under its natural reading; \emph{Ambiguous} if it holds under one reasonable reading and fails under another. \emph{Documented}: where the error was reported before; W--A is the Weil--Adhikary solutions manual~\protect\citemethods{weil2026solutions}. \emph{Lean refutation}: \emph{sound} if the theorem as stated contradicts the printed claim, otherwise the column states what the theorem falls short of. The system corrected the last 12 items without a Lean refutation.}
\label{tab:errata}\\
\toprule
Item & What is wrong & Verdict & Documented & Lean refutation \\
\midrule
\endfirsthead
\multicolumn{5}{@{}l}{\textit{Extended Data Table~\ref{tab:errata} (continued)}}\\
\toprule
Item & What is wrong & Verdict & Documented & Lean refutation \\
\midrule
\endhead
\bottomrule
\endlastfoot
Ex.~4.11 (p.~176) & Eq.~(4.13), $U=e^{i\alpha}R_{\hat n}(\beta)R_{\hat m}(\gamma)R_{\hat n}(\delta)$, is claimed for any non-parallel axes but holds only for $\hat m\perp\hat n$; with $\hat n=\hat z$, $\hat m=(\tfrac35,0,\tfrac45)$ it cannot reach $X$ & Error & Errata~\cite{nielsen2004errata}; W--A & Sound \\
Ex.~4.15 (p.~177) & The cross term in Eqs.~(4.20) and (4.22) must be $+s_1s_2\,\hat n_2\times\hat n_1$; the printed sign is the law for the reverse order & Error (sign) & Errata & Witness differs only by a global phase \\
Ex.~4.45 (p.~198) & Read literally, the $T$-gate variant has entries in $\mathbb{Z}[i]$; the correct ring is $\mathbb{Z}[e^{i\pi/4}]$ & Ambiguous (wording) & --- & Refutes the literal reading \\
Thm.~5.1 (p.~229) & The hypothesis $|s/r-\varphi|\le 1/2r^2$ must be strict; it fails only for $r=1$, $\varphi=s-\tfrac12$ & Error (boundary) & Not found & Sound \\
Thm.~5.3 (p.~233) & The bound $1-2^{-m}$ should be $1-2^{-(m-1)}$; for $N=21$ only 6 of 12 units succeed & Error & Errata; ref.~\citemethods{willsch2023shor} & Statement also ranges over primes \\
Ex.~8.23 (p.~381) & The single operator $E_1^{\mathrm{dr}}$ of Eq.~(8.115) violates completeness ($\sum_k E_k^\dagger E_k$ has eigenvalue $1+\gamma$) and must be split in two & Error & Course solutions~\citemethods{shor2006hw9} & Last step not formalised \\
Ex.~8.30 (p.~386) & With the time constants of Eq.~(7.144), amplitude damping gives $T_2=2T_1$ and adding phase damping $T_2<2T_1$; as rates, $\Gamma_2=\Gamma_1/2$ and $\Gamma_2>\Gamma_1/2$. The printed $T_2\le T_1/2$ fails under every reading & Error (factor and inequality) & Course notes~\citemethods{lund2019handin} & Sound (rate reading) \\
Ex.~9.16 (p.~411) & $\langle m|A\otimes B|m\rangle=\operatorname{tr}(A^{T}B)$, not $\operatorname{tr}(A^\dagger B)$ (Eq.~9.73) & Error (typo) & Errata & Sound \\
Prob.~9.1 (p.~423) & The infimum in Eq.~(9.145) equals $F^2$, not $F$ & Error (typo) & Errata & Sound \\
Ex.~10.34 (p.~457) & The ``if'' direction fails: $\langle X,Z\rangle$, and the commuting $\langle X,-X\rangle$, contain $-I$ & Error & Community solutions~\citemethods{zakaryan2022solutions} & Sound \\
Ex.~10.38 (p.~461) & Agreement on the conjugates of $Z_1,Z_2,X_1,X_2$ fixes $U$ only up to a global phase ($V=-U$ satisfies the hypothesis), so ``$U=V$'' fails; true: $U=e^{i\theta}V$ & Error (global phase) & Not found & Sound \\
Ex.~10.66 (p.~487) & $TX=e^{-i\pi/4}SX$ is false, not even up to a phase; it should read $TXT^\dagger=e^{-i\pi/4}SX$ & Error (typo) & Errata; W--A; community solutions~\citemethods{zakaryan2022solutions} & Sound \\
Ex.~11.16 (p.~516) & The ``if'' direction fails: the $\rho^A_i$ must be identical, not merely share an eigenbasis & Error & W--A & Sound \\
Prob.~11.3 (p.~526) & Eq.~(11.136), $S(A,B|C)\ge S(A|C)-S(B|C)$, fails for the GHZ state ($-1$ against $0$); $S(A,B|C)\ge S(A|C)-S(B)$ holds & Error & W--A & Sound \\
Ex.~12.9 (p.~553) & The erasure channel's capacity exceeds the binary symmetric channel's only for $p<0.773$; true under the usual $p\le\tfrac12$ & Ambiguous (range of $p$) & W--A & Refutes $p=1$ only \\
Thm.~12.16 (p.~584) & Eq.~(12.172) drops the $1/\ln 2$ of its source~\citemethods{bennett1995generalized}; a universal family $\{0,1\}^5\to\{0,1\}^4$ gives $3.445<3.5$ & Error (constant) & Not found & Weaker entropy definition only \\
\midrule
Prob.~2.2(3) (p.~118) & Eq.~(2.232), $\mathrm{Sch}(\psi)\ge|\mathrm{Sch}(\varphi)-\mathrm{Sch}(\gamma)|$ for $|\psi\rangle=\alpha|\varphi\rangle+\beta|\gamma\rangle$, fails if $\alpha=0$ or $\beta=0$ (e.g.\ $\alpha=0$, $\varphi$ of Schmidt number 3, $\gamma$ a product state); it holds for $\alpha,\beta\ne0$ & Ambiguous (amplitudes) & Not found & None; corrected statement proved \\
Ex.~5.18 (p.~234) & The final $\gcd(64-1,19)=7$ should read $\gcd(64-1,91)=7$; $\gcd(63,19)=1$ & Error (typo) & Errata & None; corrected statement proved \\
Ex.~5.20 (p.~238) & The root-of-unity sum in Eq.~(5.69) equals $N/r$, not $\sqrt{N/r}$ & Error (typo) & Errata; community solutions~\citemethods{zakaryan2022solutions}; W--A & None; corrected statement proved \\
Ex.~5.22 (p.~239) & In Eq.~(5.72) the unnormalised double sum is $r^{3/2}$ times the right side, and it is non-zero iff $\ell_1\equiv s\ell_2 \pmod r$, not when ``$\ell_1/s-\ell_2$ is a multiple of $r$'' & Error (constant) & W--A & None; corrected statement proved \\
Ex.~5.23 (p.~239) & Eq.~(5.73) carries the forward sign $e^{-2\pi i(\ell_1x_1+\ell_2x_2)/r}$, so the sum is a multiple of $|f(-x_1,-x_2)\rangle$, not $|f(x_1,x_2)\rangle$ & Error (sign) & Community solutions~\citemethods{zakaryan2022solutions}; W--A & None; printed sum computed, corrected statement proved \\
Ex.~5.26 (p.~242) & Assumes that every subgroup of a product of cyclic groups splits along the factors; the diagonal of $\mathbb{Z}_2\times\mathbb{Z}_2$ does not & Error (premise) & Not found & None; result proved for split subgroups \\
Ex.~7.18 (p.~303) & $e^{-iHt}$ for the printed $H$ of Eq.~(7.76) has $\langle00|U|00\rangle=e^{+i\delta t}$ and off-diagonal $+i(g/\Omega)\sin\Omega t$; Eq.~(7.77) prints both with the opposite sign & Error (sign) & Errata (Eq.~7.78) & None; corrected statement proved \\
Ex.~7.27 (p.~314) & With the printed $j_z=(Z_1+Z_2+Z_3)/2$, the $m$ labels of the $j=3/2$ states (7.98)--(7.101) have the wrong sign ($j_z|111\rangle=-\tfrac32|111\rangle$); the same slip is in (7.94) and (7.96) & Error (sign) & W--A & None; corrected statement proved \\
Ex.~7.29 (p.~316) & Eq.~(7.110) prints $\sin^2\frac12(\omega-\omega_0)^2t$; the argument is not squared, and as printed no constant decay rate results & Error (typo) & Errata; W--A & None; corrected statement proved \\
Ex.~7.36 (p.~329) & Eqs.~(7.141) and (7.142) drop the $2^{-n}$ of Eq.~(7.140), and no single convention fits both; with the book's $H=\frac{\hbar\omega}{2}Z$ per spin, the coefficient in (7.142) should be $\hbar\omega_B/2k_BT$ & Error (normalisation) & W--A & None; corrected statement proved \\
Ex.~7.38 (p.~332) & Since $R_{x1}^2=-iX_1$, the left side of (7.150) equals $-e^{iaZ_1t}$; (7.150) and (7.151) drop a global $-1$ & Error (global phase) & W--A & None; corrected statement proved \\
Ex.~7.48 (p.~338) & The drawn circuit gives $(|00\rangle-|11\rangle)/\sqrt2$ with the coupling period $e^{+i\pi Z_1Z_2/4}$ of (7.152), and $(|01\rangle+|10\rangle)/\sqrt2$ with $e^{-i\pi Z_1Z_2/4}$; read literally, (7.169) makes the period $-I$ & Ambiguous (sign convention) & W--A & None; printed state proved with the last pulse reversed \\
\end{longtable}
\endgroup
\endgroup
\end{document}